\documentclass[journal=jacsat,manuscript=article]{achemso}
\usepackage{chemformula} 
\usepackage[T1]{fontenc} 

\usepackage{graphicx}
\usepackage{color}
\usepackage{dcolumn}
\usepackage{bm}
\usepackage{hyperref}
\usepackage[nolist,nohyperlinks]{acronym}
\usepackage{CJK}
\usepackage{braket}
\usepackage{nicefrac}
\usepackage{amsmath}
\definecolor{cblue}{RGB}{19,107,192}
\hypersetup{colorlinks=true,linkcolor=cblue,citecolor=cblue,urlcolor=cblue}
\usepackage{soul}
\usepackage{multirow}
\usepackage{booktabs}

\title{Self-Intercalation induced Triple-$Q$ Noncoplanar Magnetic Order with Local Scalar Spin Chirality in van der Waals Cr$_{4.92}$Te$_{8}$}

\author{Qiang Zhang}
\email{zhangq6@ornl.gov}
 \affiliation{Neutron Scattering Division, Oak Ridge National Laboratory, Oak Ridge, Tennessee 37831, USA}
 \affiliation{Department of Physics and Astronomy, Louisiana State University, Baton Rouge, LA 70803, USA}
 
\author{Guixin Cao}
 \affiliation{Department of Physics and Astronomy, Louisiana State University, Baton Rouge, LA 70803, USA}

 \author{Xiaoping Wang}
\affiliation{Neutron Scattering Division, Oak Ridge National Laboratory, Oak Ridge, Tennessee 37831, USA}

\author{Tsung-Han Yang}
\affiliation{Neutron Scattering Division, Oak Ridge National Laboratory, Oak Ridge, Tennessee 37831, USA}

 \author{Matthias Frontzek}
\affiliation{Neutron Scattering Division, Oak Ridge National Laboratory, Oak Ridge, Tennessee 37831, USA}

\author{Rongying Jin}
\email{rjin@mailbox.sc.edu}
\affiliation{SmartState Center for Experimental Nanoscale Physics, Department of Physics and Astronomy, University of South Carolina, Columbia, SC 29208, USA}
\affiliation{Department of Physics and Astronomy, Louisiana State University, Baton Rouge, LA 70803, USA}

\date{\today}

\begin{document}

\begin{tocentry}

 \begin{center}
   \includegraphics[width=8.4cm,height=4.67cm,keepaspectratio]{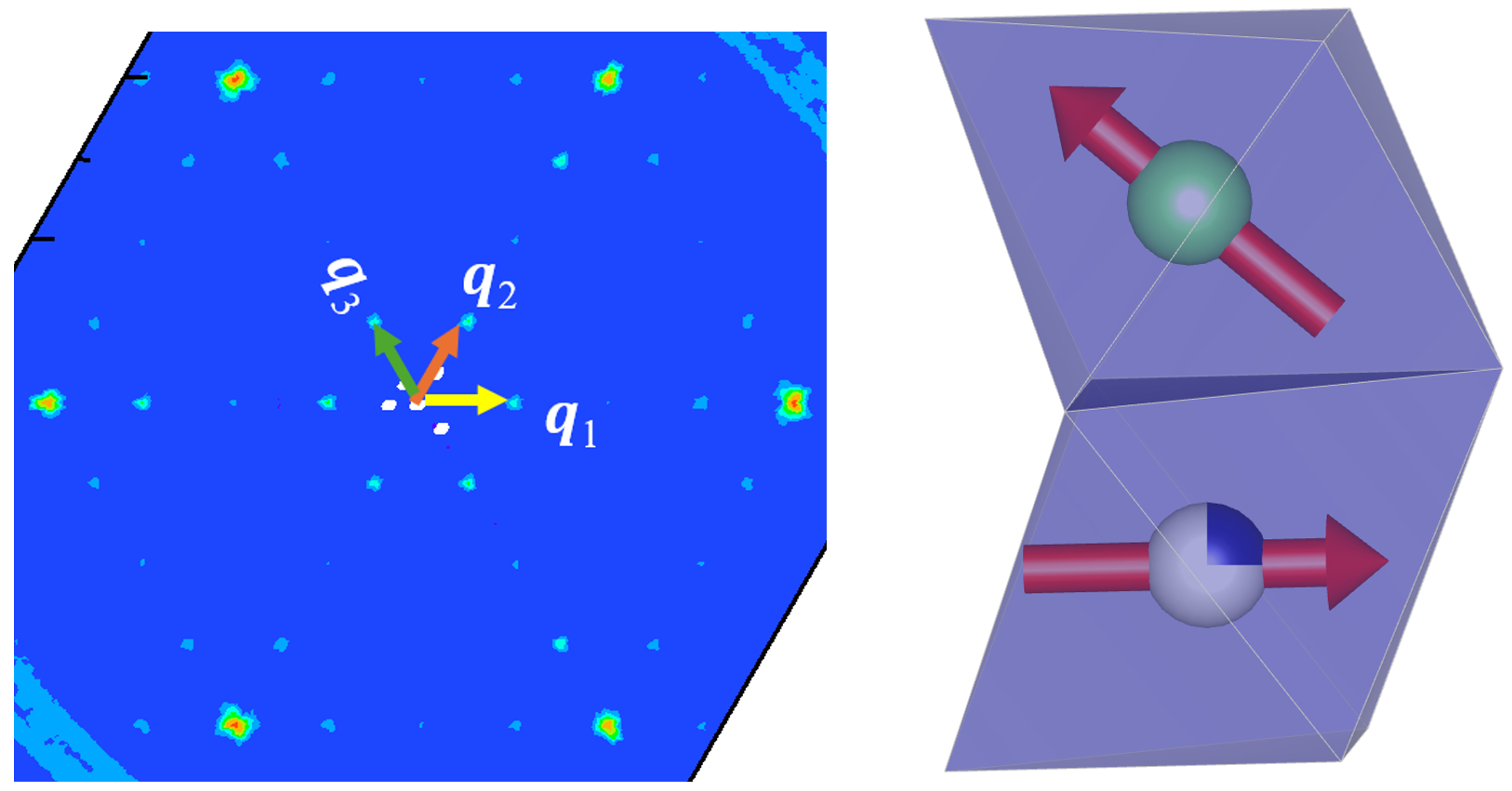}    
 \end{center}
\end{tocentry}
 
\begin{abstract}

Self-intercalation provides a powerful chemical route for programming magnetism in van der Waals materials by creating new cation sublattices and competing exchange pathways. In the chromium telluride family Cr$_{1+x}$Te$_2$, exploring the relationship between self-intercalation and the complex magnetic order is essential for understanding the magnetic behavior and topological properties of this system, yet it remains challenging because self-intercalation generates multiple crystallographically distinct Cr sublattices with different local environments and substantial partial occupancy. Here we determine the magnetic phase evolution of trigonal Cr$_{4.92}$Te$_8$, a self-intercalated van der Waals chromium telluride containing four inequivalent Cr sites, by combining single-crystal neutron diffraction with magnetization, specific-heat, and electrical-resistivity measurements. Cr$_{4.92}$Te$_8$ undergoes ferromagnetic ordering below $T_c = 165$ K, followed by a transition at $T_t = 75$ K into a rare triple-$Q$ noncoplanar magnetic state containing ferromagnetic component and head-to-head/tail-to-tail antiferromagnetic components. The low-temperature phase hosts local scalar spin chirality in the fully occupied Cr$_2$/Cr$_3$ layers, while the partially occupied intercalated Cr$_4$ sublattice acts as a key chemical degree of freedom that introduces competing interactions and stabilizes the triple-$Q$ order. The magnetic structures established here further imply anomalous Hall behavior in the ferromagnetic phase and field-configuration-dependent topological Hall behavior in the noncoplanar phase, consistent with prior transport observations in closely related trigonal Cr$_5$Te$_8$. More broadly, our results show how self-intercalation and vacancy chemistry can reorganize exchange interactions to induce chirality-bearing noncoplanar magnetism in layered tellurides.\footnote{Copyright  notice: This  manuscript  has  been  authored  by  UT-Battelle, LLC under Contract No. DE-AC05-00OR22725 with the U.S.  Department  of  Energy.   
The  United  States  Government  retains  and  the  publisher,  by  accepting  the  article  for  publication, 
acknowledges  that  the  United  States  Government  retains  a  non-exclusive, paid-up, irrevocable, world-wide license to publish or reproduce the published form of this manuscript, 
or allow others to do so, for United States Government purposes.  
The Department of Energy will provide public access to these results of federally sponsored  research  in  accordance  with  the  DOE  Public  Access  Plan 
(http://energy.gov/downloads/doe-public-access-plan)}

\end{abstract}

\clearpage 
\maketitle
\section{Introduction}

Van der Waals magnets provide a versatile platform for exploring how crystal chemistry can be used to create emergent magnetic and electronic states in low-dimensional solids.\cite{Huang2017,Gong2017,Deng2018} Because the layers are connected by weak interlayer bonding, these materials can accommodate substantial structural flexibility through stacking variations, interlayer occupancy, and defect formation. Among the available chemical routes for tuning layered magnets, self-intercalation\cite{Deng2018,Zhang2022} is particularly intriguing because it does more than introduce carriers or dilute disorder: it creates new crystallographic sites, modifies local coordination environments, and generates additional exchange pathways within an otherwise layered host lattice. Self-intercalated van der Waals materials therefore offer a chemically rich setting for realizing exotic magnetic order, topological spin responses and emergent structure-property relationships.

\begin{figure*}[htbp]
\centering 
\includegraphics[width=1\linewidth]{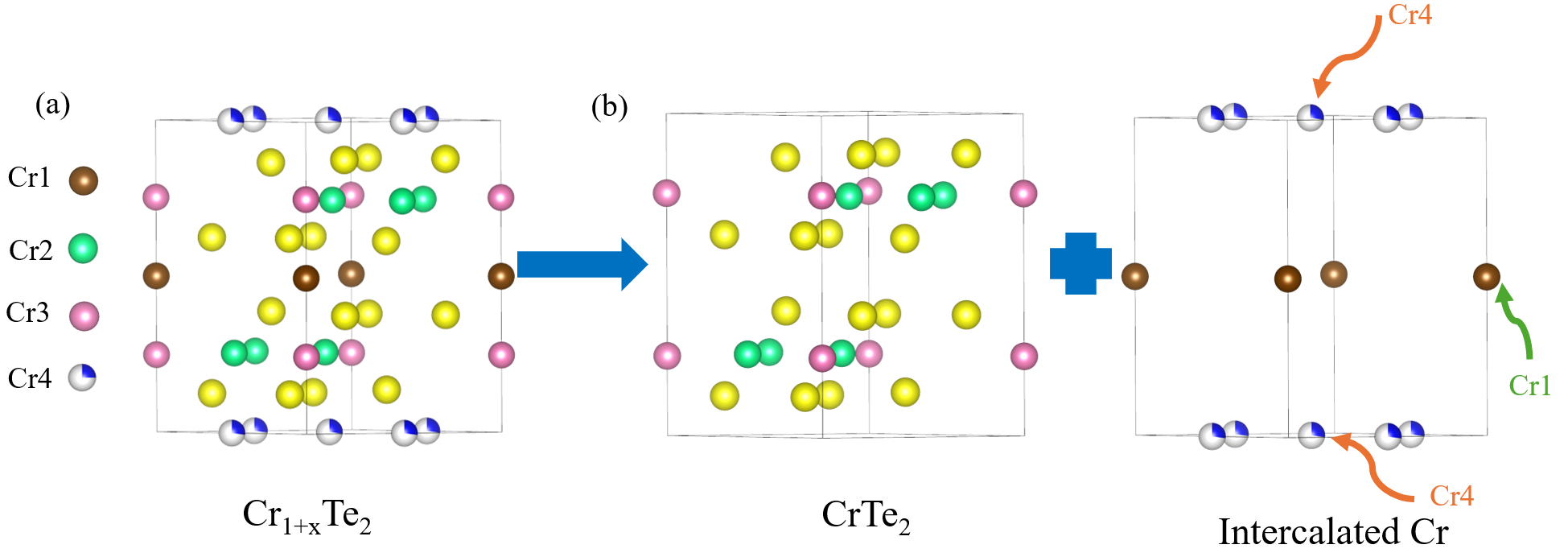}
\caption{(a-b) Crystal structure of the intercalated van der Waals material Cr$_{1+X}$Te$_{2}$ ($x\approx0.23$) consisting of fully-occupied parent structure CrTe$_{2}$ and two layers of intercalated Cr atoms. 
}
\label{CrystalStructure}
\end{figure*}

Chromium tellurides in the Cr$_{1+x}$Te$_2$ family\cite{Zhang2021,Sun2020,Yang2023,Wontcheu2009} are a notable example of this tunability and have attracted tremendous interest for both fundamental research and potential applications, owing to their room-temperature ferromagnetism \cite{Zhang2021,Sun2020,Yang2023,Wontcheu2009}, diverse crystallographic structures, and intriguing physical properties\cite{Goswami2024,Abuawwad2023,Tang2022,Saha2022}. As illustrated in Fig. \ref{CrystalStructure}, these compounds may be viewed as derivatives of layered CrTe$_2$, in which excess Cr atoms occupy interlayer van der Waals gaps to produce a wide range of compositions, vacancy patterns, and crystallographic variants.  Their structural, magnetic, and electronic properties are highly sensitive to the concentration and arrangement of these self-intercalated Cr ions, as well as to synthesis conditions. In particular, compositions in the range $0.2 < x < 0.5$ have attracted considerable attention because they display especially rich magnetism together with unusual transport and topological phenomena. Anomalous Hall effect (AHE) has been reported in both trigonal\cite{Liu2018,Wang2019} and monoclinic polymorphs\cite{Jiang2020,Purwar2023}, while topological Hall effects (THEs) have been observed at lower temperatures and attributed to noncoplanar or otherwise complex magnetic textures\cite{Wang2019,Purwar2023}. Several self-intercalated Cr$_{1+x}$Te$_2$ materials have also been reported to host skyrmion\cite{Liu2025,Zhang2023,Li2022}, or bubble-like\cite{Liu2025} spin textures in this composition range. These observations point to a close relationship between self-intercalation chemistry, competing magnetic interactions, and emergent topological responses.

A major challenge is that self-intercalation produces multiple crystallographically distinct Cr sublattices with different local environments and, in many cases, substantial partial occupancy.\cite{Huang2008,Cao2019,Liu2019} This structural complexity makes it difficult to determine how site-selective chemistry controls exchange interactions and stabilizes the observed low-temperature magnetic phases. As a result, much of the current understanding of Cr$_{1+x}$Te$_2$ has relied on bulk magnetic and transport measurements\cite{Liu2018,Wang2019,Jiang2020,Purwar2023} or on magnetic models derived primarily from powder neutron diffraction\cite{Huang2008,Guratinder2026} owing to the lack of high-quality crystals. Furthermore, the magnetic structures proposed thus far have largely been discussed within a single-$Q$ framework,\cite{Huang2008,Jiang2020,Guratinder2026} even though the reported Hall responses and skyrmion-related phenomena suggest that more complex spin textures may be relevant.\cite{Wang2019,Liu2025} Very recently, triple-$Q$ noncoplanar magnetic order with scalar spin chirality has been experimentally identified in only very few materials, such as CoTa$_3$S$_6$\cite{Takagi2023,Pyeongjae2023} and CoNb$_3$S$_6$\cite{Takagi2023}, where it has been associated with experimentally observed AHE or THE responses. The rarity of such chirality-bearing multiple-$Q$ magnetic states in real materials underscores the importance of directly determining whether chemically tunable self-intercalated van der Waals chromium tellurides can stabilize related noncoplanar magnetic phases.

Here we investigate trigonal Cr$_{4.92}$Te$_8$, corresponding to Cr$_{1+x}$Te$_2$ with $x \approx 0.23$, as a model system for understanding how self-intercalation and site occupancy govern complex magnetism in layered chromium tellurides. Below $T_{C}$=165 K, a ferromagnetic order develops on the Cr2/Cr3 sublattices, with negligible moments from the intercalated Cr1 and Cr4 sites. Upon further cooling to $T_{t}=75$ K, the system evolves into a novel triple-$Q$ canted configuration containing both ferromagnetic and antiferromagnetic components, with propagation vectors ($\frac{1}{2}$, 0, 0), (0, $\frac{1}{2}$, 0) and (- $\frac{1}{2}$, $\frac{1}{2}$, 0). The Cr2/Cr3 sublattices adopt a noncoplanar magnetic structure involving local scalar spin chirality. The antiferromagnetic components of Cr spins exhibit head-to-head/tail-to-tail arrangements, in which two semi-circular segments are formed in the fully occupied Cr2/Cr3 and the intercalated Cr4 sublattices. We found the partially occupied intercalated Cr$_4$ sublattice plays a key role in introducing the competing interactions that stabilize the triple-$Q$ antiferromagnetic components. These results establish a direct structure--magnetism relationship in self-intercalated Cr$_{1+x}$Te$_2$ and provide a microscopic framework for understanding field-dependent Hall responses in this class of van der Waals magnets.

\section{Experimental Methods}

Single crystalline Cr$_{4.92}$Te$_{8}$ was grown by the self-flux method with Te as the flux. The mixture of Cr (99.99\%, Alfa Aesar) and Te (99.999\%, Alfa Aesar) powder with a ratio of 1 : 10 was mixed, ground and sealed in an evacuated quartz tube. The mixture was then heated up to 1150 $^{\circ}$C at a rate of 200 $^{\circ}$C/h. After being held at 1150 $^{\circ}$C for 24 h, the system was cooled to 900 $^{\circ}$C at a rate of -2 $^{\circ}$C/h. It was then quenched to room temperature.

The chemical composition of the shiny single crystals was determined via wavelength-dispersive x-ray spectroscopy (WDS) (JEOL JXA-8230) measurements. The electrical resistivity and specific heat were measured in a Physical Property Measurement System (PPMS-14T, Quantum Design). A standard four-probe configuration with DC current was employed for resistivity measurements. The magnetization was measured using a Superconducting Quantum Interference Device (SQUID) magnetometer (MPMS-7T, Quantum Design).
 
Two single crystals were chosen for neutron diffraction measurements using the time-of-flight neutron diffractometer TOPAZ and the constant-wavelength neutron diffractometer  WAND$^2$ , both situated at Oak Ridge National Laboratory (ORNL) in the United States. At TOPAZ, a cryogenic goniometer enabled measurements over a temperature range of 5 K to 300 K. A single crystal with dimensions of 3.0 mm $\times$ 1.6 mm $\times$ 0.3 mm was selected for full data collection at 220 K, 100 K, and 5 K. The crystal was rotated through a wide angle of 180$^{\circ}$ to survey elastic peaks across a broad region of reciprocal space. The integrated intensities of the Bragg peaks were extracted using Python scripts provided at TOPAZ\cite{Arthur2014}. To track the temperature dependence of the nuclear and magnetic peaks, two independent data collections were performed at fixed orientations, with a ramping rate of 2 K/min, covering the ranges of 5--100 K and 100--220 K, respectively. The neutron data were combined after applying Lorentz factor corrections, neutron absorption corrections, and normalization to vanadium and proton charge standards using Mantid\cite{Bilheux2014}.

At  WAND$^2$ , another piece of single crystal was aligned in the (H K 0) and (H 0 L) planes for the data collection at 220, 100 and 5 K. The results are consistent with those obtained from the TOPAZ experiment. However, the  WAND$^2$  experiment provided complementary data on the temperature dependence of a few low-$Q$ magnetic peaks, which were not captured by the TOPAZ measurements. The crystal and magnetic structures were determined using the JANA crystallographic computing system \cite{Vaclav2023}, the Bilbao crystallographic server\cite{Aroyo2006} and ISODISTORT\cite{Branton2006}.

\section{Results}

\subsection{Crystal structure}
\begin{figure}[htbp]
\centering 
\includegraphics[width=0.9\linewidth]{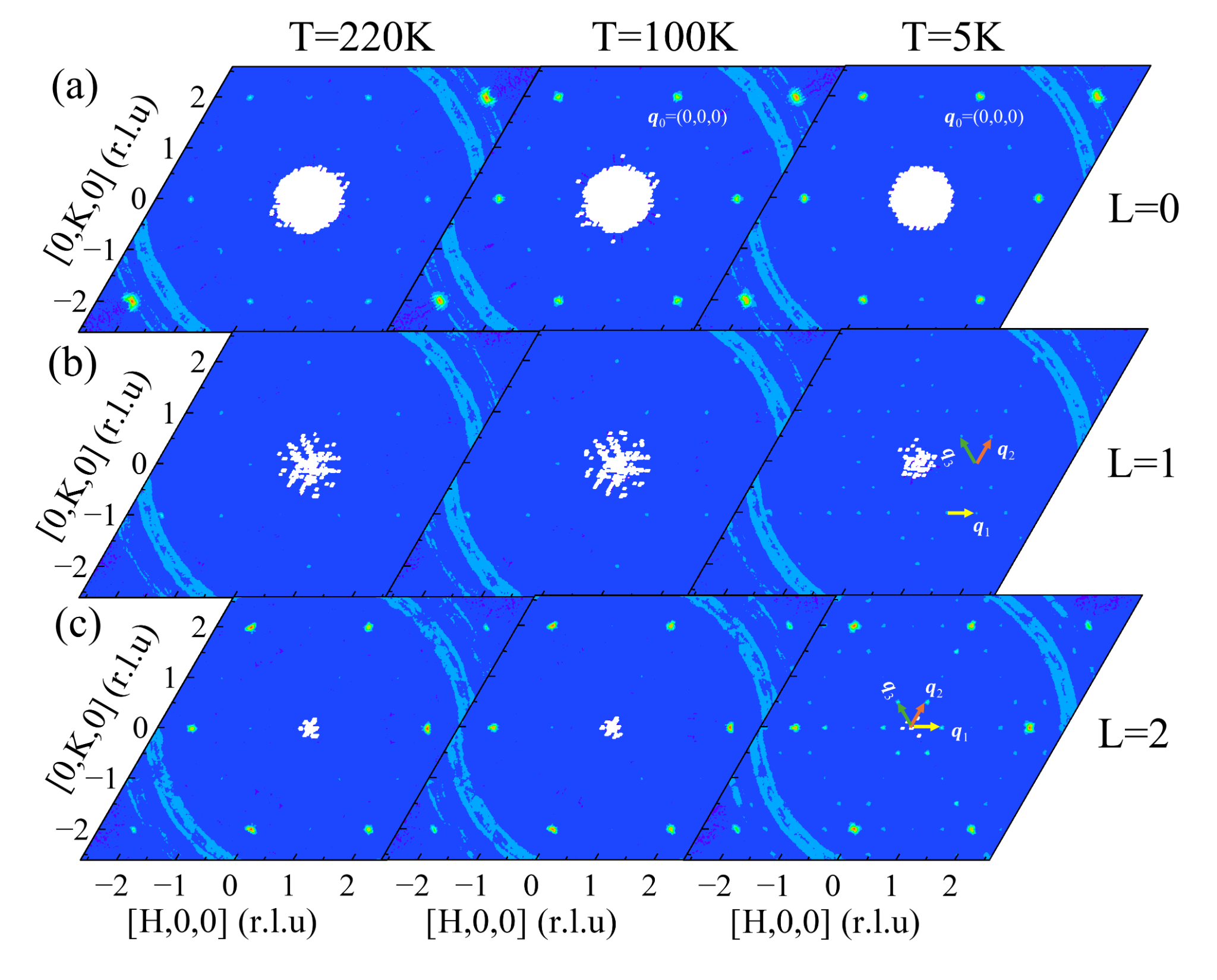}
\caption{ Single-crystal neutron diffraction patterns in (a) the (\textit{H, K, 0}), (b) (\textit{H, K, 1}) and (c) (\textit{H, K, 2}) planes at 220, 100 and 5 K. 
}
\label{Neutron1}
\end{figure}

\begin{figure}[htbp]
\centering \includegraphics[width=0.9\linewidth]{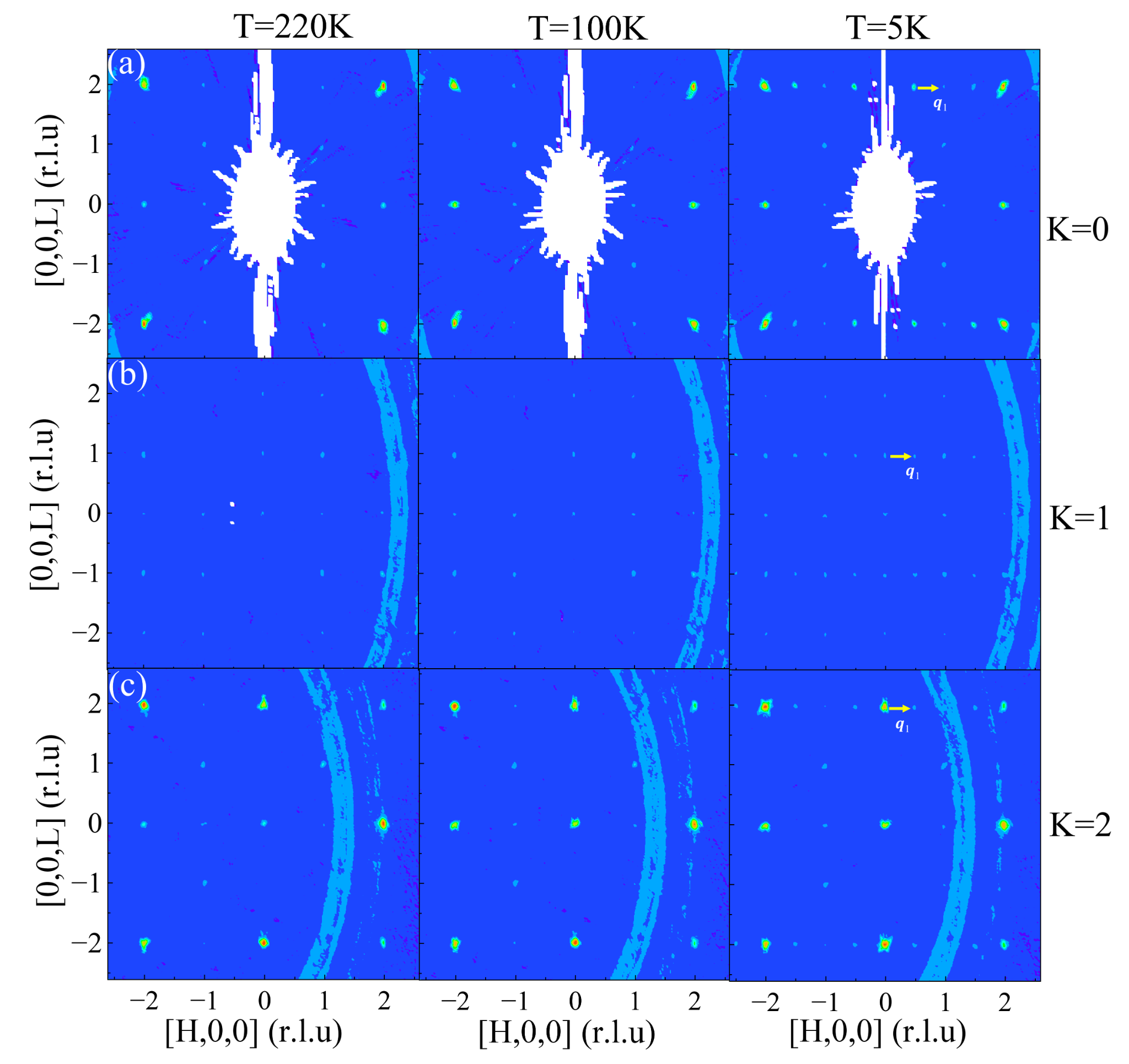}
\caption{ 
Single-crystal neutron diffraction patterns in (a) the (\textit{H, 0, L}), (b)(\textit{H, 1, L}) and (c) (\textit{H, 2, L}) planes at 220, 100 and 5 K. 
}
\label{Neutron2}
\end{figure}

To determine the crystal structure, single-crystal neutron diffraction was performed at 220 K, 100 K, and 5 K. The diffraction patterns are shown in Figs. \ref{Neutron1} and \ref{Neutron2} plotted for ($H,K,L$) with $K$ = 0, 1, 2 and $L$ = 0, 1, 2, respectively. The fits to the TOPAZ data reveal a trigonal structure with the space group $P\bar{3}m1$ (No. 164), similar to the previously reported structure in Cr$_{4.67}$Te$_{8}$ \cite{Cao2019} and Cr$_{5}$Te$_{8}$\cite{Wang2024,Liu2019}. The three-dimensional representation of the crystal structure is illustrated in Fig. \ref{CrystalStructure}(a).  Comparison of the observed and calculated structure factors of the nuclear reflections at 220 K are shown in the Fig. S1(a) in the Supporting Information. There are four different Cr sites: Cr1, Cr2, Cr3, and Cr4. While Cr1 and Cr4 form self-intercalated layers, Cr2 and Cr3 ions constitute a quasi-layer with close $z$ coordinates (0.2579(4) for Cr2 and 0.2487(5) for Cr3). All Cr atoms are in a CrTe$_{6}$ octahedral environment. Note that Cr1, Cr2, and Cr3 are fully occupied, whereas the Cr4 site has approximately a 73\% vacancy. The composition was refined to be Cr$_{4.92}$Te$_{8}$, consistent with the result through our wavelength-dispersive X-ray spectroscopy (WDS) measurements. The lattice constants at 220 K were refined to be $a=b=$ 7.8467(3) \AA{} and $c=$ 11.9727(5) \AA{}. The lattice constants are very close to those reported for isostructural Cr$_{5}$Te$_{8}$\cite{Wang2024,Liu2019}. Clearly, Cr$_{4.92}$Te$_{8}$ does not exhibit any structural transitions down to 5 K.

\begin{table*}
\centering
\caption{Atomic coordinates, occupancies, and anisotropic displacement parameters of Cr$_{4.92}$Te$_{8}$. The space group is \(P\bar{3}m1\) (No.~164). The lattice constants are \(a=b=7.8467(3)\,\text{\AA}\) and \(c=11.9727(5)\,\text{\AA}\), with \(\alpha=\beta=90^\circ\) and \(\gamma=120^\circ\).}
\label{tab:atomic_adp}
\small
\setlength{\tabcolsep}{4pt}
\resizebox{\textwidth}{!}{%
\begin{tabular}{lllllllllll}
\hline
Atom & \(x\) & \(y\) & \(z\) & Occ. & \(U_{11}\) & \(U_{22}\) & \(U_{33}\) & \(U_{12}\) & \(U_{13}\) & \(U_{23}\) \\
\hline
Te1 & 0.3333      & 0.6667      & 0.3901(4)  & 1      & 0.0060(3) & 0.0060(3) & 0.0031(4) & 0.00302(16) & 0 & 0 \\
Te2 & 0.6667      & 0.3333      & 0.1381(3)  & 1      & 0.0060(3) & 0.0060(3) & 0.0031(4) & 0.00302(16) & 0 & 0 \\
Te3 & 0.1708(4)   & 0.8292(4)   & 0.1241(2)  & 1      & 0.0060(3) & 0.0060(3) & 0.0031(4) & 0.00302(16) & 0 & 0 \\
Te4 & 0.8281(4)   & 0.1719(4)   & 0.3764(2)  & 1      & 0.0060(3) & 0.0060(3) & 0.0031(4) & 0.00302(16) & 0 & 0 \\
Cr1 & 0.0000      & 0.0000      & 0.5000     & 1      & 0.0021(4) & 0.0021(4) & 0.0021(8) & 0.0010(2)   & 0 & 0 \\
Cr2 & 0.48742(17) & 0.51258(17) & 0.2579(4)  & 1      & 0.0021(4) & 0.0021(4) & 0.0021(8) & 0.0010(2)   & 0 & 0 \\
Cr3 & 0.0000      & 0.0000      & 0.2487(5)  & 1      & 0.0021(4) & 0.0021(4) & 0.0021(8) & 0.0010(2)   & 0 & 0 \\
Cr4 & 0.0000      & 0.5000      & 0.0000     & 0.2769 & 0.0021(4) & 0.0021(4) & 0.0021(8) & 0.0010(2)   & 0 & 0 \\
\hline
\end{tabular}%
}
\end{table*}

\subsection{Two phase transitions}

\begin{figure}[H]
\centering \includegraphics[width=0.7\linewidth]{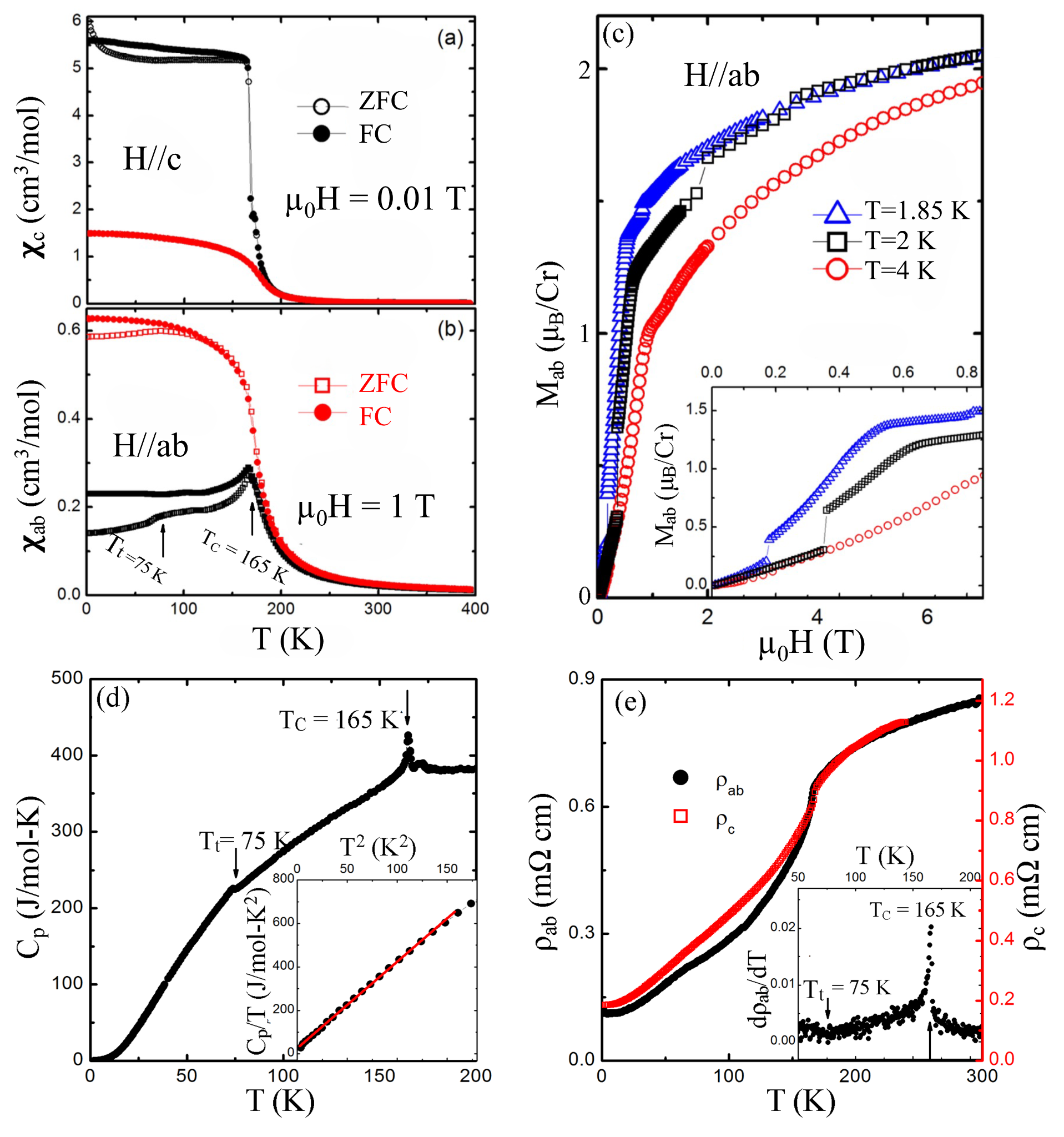}
\caption{
Temperature dependence of the magnetic susceptibility with fields of 0.01 T and 1 T applied along (a) the $c$ axis and (b) the $ab$ plane. (c) Field dependence of the magnetization at 1.8 K, 2 K and 4 K. (d) Temperature dependence of the specific heat. Inset: low-temperature specific heat plotted as C/T versus T$^2$. (e) Temperature dependence of the electrical resistivity along the $ab$ plane and $c$ axis, respectively. Inset: temperature derivative of the in-plane resistivity.
}
\label{MandTransport} 
\end{figure}
 Figs. \ref{MandTransport}(a) and (b) show the temperature dependence of the magnetic susceptibility ($\chi$) with the magnetic field applied along the \textit{c} axis and the \textit{ab} plane, respectively. For $\mu_{0}H$ = 0.01 T and 1 T, the magnetic susceptibility under the zero-field-cooling (ZFC) and field-cooling (FC) conditions reveals a sharp rise due to a clear magnetic transition at $T_{\rm{C}}=165$ K. In all cases, $\chi_c$ $>$ $\chi_{ab}$, indicating the magnetic easy axis is along the \textit{c} axis. Interestingly, $\chi_{ab}$ gradually reveals a difference between ZFC and FC cases below $T_{\rm{t}}=75$ K, while it is less obvious in $\chi_c$. By measuring the field dependence of the magnetization along the \textit{ab} plane (M$_{ab}$) as shown in Fig. \ref{MandTransport}(c), we find that M$_{ab}$ does not exhibit conventional ferromagnetic characteristics. Instead, a small field leads to a jump in M$_{ab}$ as demonstrated in the inset of Fig. \ref{MandTransport}(c) at low temperatures, suggesting a field-induced magnetic structure transformation and that the ground state is not purely ferromagnetic.

To characterize the ground state, we performed specific heat measurements at zero field. Fig. \ref{MandTransport}(d) displays the temperature dependence of the specific heat, which reveals two anomalies with a stronger one at $T_{\rm{C}}=165$ K and a weaker one at $T_{\rm{t}}$ = 75 K. This indicates that the system experiences two phase transitions. Compared to the more Cr-deficient Cr$_{4.67}$Te$_{8}$ in our previous work\cite{Cao2019}, the specific heat anomaly at $T_{\rm{t}}$ is stronger in Cr$_{4.92}$Te$_{8}$, suggesting that a higher Cr content favors the second phase transition. Interestingly, the low-temperature specific heat can be described by C$/$T = $\gamma$ + $\beta$T$^2$ with $\gamma$ = 24.67 mJ$/$mol K$^2$ and $\beta$ = 3.97 mJ$/$mol K$^4$. The red line in the inset of Fig. \ref{MandTransport}(d) represents the fitting result. The good fitting suggests that the specific heat mainly consists of electronic ($\gamma$T) and phonon ($\beta$T$^3$) contributions with the negligible magnetic component. The magnetic entropy is likely released at high temperatures.

The finite $\gamma$ value implies that there is finite density of states at the Fermi level. Indeed, the temperature dependence of the electrical resistivity, shown in Fig. \ref{MandTransport}(e), reveals metallic behavior along both the \textit{ab} plane ($\rho_{ab}$) and the \textit{c} axis ($\rho_{c}$). At $T_{\rm{C}}$, both $\rho_{ab}$ and $\rho_{c}$ decrease, indicating reduced scattering in the ferromagnetic state. While $\rho_{c}(T)$ varies smoothly across $T_{\rm{t}}$, there is a clear anomaly in $\rho_{ab}$.

\subsection{Ferromagnetic state at $T_{\rm{t}} < T < T_{\rm{C}}$}
\begin{figure*} 
\centering \includegraphics[width=1\linewidth]{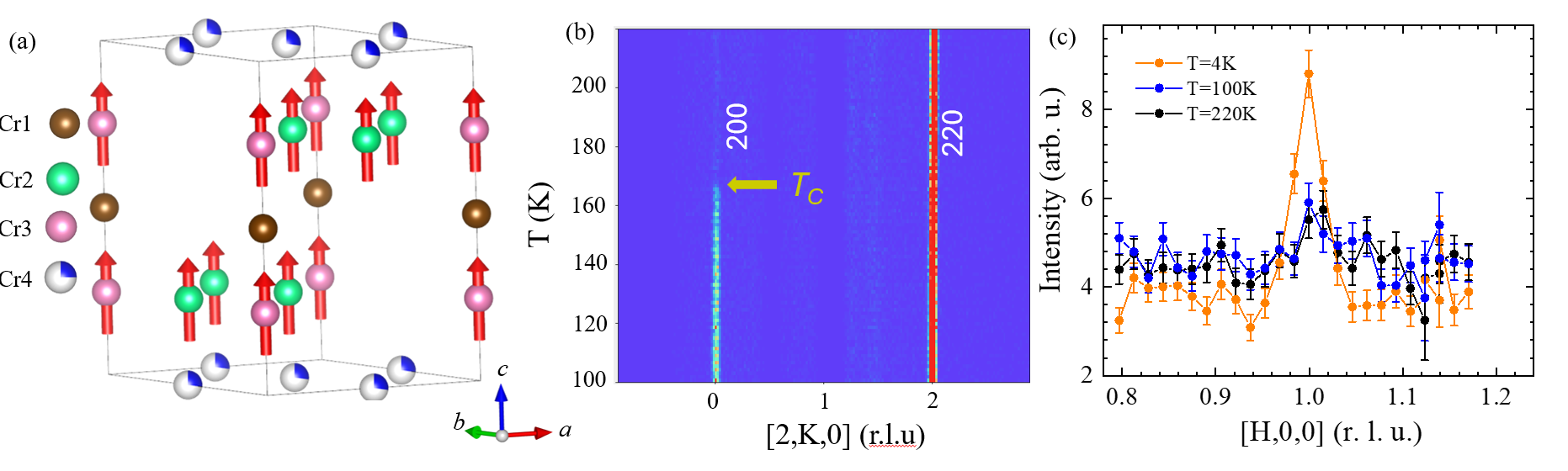}
\caption{
(a) Ferromagnetic structure at T$<$$T_{\rm{C}}$, (b) Temperature dependence of the 200 and 220 reflections and (c) $H$ scan through the 100 Bragg peak at 220, 100 and 5 K. 
}
\label{MagneticStructure1} 
\end{figure*}

Upon cooling below $T_{\rm{C}}=165$ K, a significant increase in the Bragg peak intensity is observed at several nuclear peak positions due to the magnetic contribution, as shown in Figs. \ref{Neutron1} and \ref{Neutron2}. The temperature dependence of the representative 200 peak intensity shown in Fig. \ref{MagneticStructure1}(b) indicates a magnetic transition at $T_{\rm{C}}$. All the magnetic reflections can be indexed within the crystal unit cell using a magnetic propagation vector $\vec{q}$ = 0. Given that the 200 peak intensity is the strongest magnetic reflection but the 004 peak reveals no magnetic reflection, the magnetic moment should point to the \textit{c} axis. Interestingly, the intensity of the nuclear peak 100 does not show any detectable change between 220 and 100 K (see Fig. \ref{MagneticStructure1}(c)), indicating that the magnetic peak intensity of 100 is much weaker than those of the 200 and 400 peaks. This indicates that it may not be a simple ferromagnetic order in the system.

The integrated intensities of all the nuclear and magnetic reflections at 100 K are best fit by a ferromagnetic order with a magnetic space group  $P\bar{3}m'1$ (No. 164.89). Comparison of the observed and calculated structure factors of the nuclear and magnetic reflections at 100 K are shown in the Fig. S1(b) in the Supporting Information. The ordered moments at the Cr2 and Cr3 sites are 2.15(5) $\mu_{B}$, pointing to the \textit{c} axis, with negligible moment at the Cr1 and Cr4 sites. This yields an averaged moment size 1.73 $\mu_{B}$ at 100 K. The magnetic structure in $T_{\rm{t}}<T<T_{C}$ is shown in Fig.~\ref{MagneticStructure1}(a). It is worth noting that this ferromagnetic structure closely resembles that observed in the isostructural Cr$_{4.67}$Te$_{8}$ at 100 K \cite{Cao2019}.

\subsection{Triple-$Q$ noncoplanar magnetic state at $T<T_{t}$}

Figures \ref{Neutron1} and \ref{Neutron2} present the single-crystal neutron diffraction patterns in the (\textit{H}, \textit{K}, \textit{L}) (\textit{L} = 0, 1, 2) and (\textit{H},\textit{K},\textit{L}) (\textit{K} = 0, 1, 2) planes, respectively. New antiferromagnetic reflections emerge below $T_{\rm{t}}$, while the signal for the ferromagnetic order persists. This indicates that the ground state involves both FM ($\vec{q_{0}}$ = 0) and AFM components. All the AFM reflections can be indexed by three propagation vectors: $\vec{q_{1}}$ = ($\frac{1}{2}$, 0, 0), $\vec{q_{2}}$ = (0, $\frac{1}{2}$, 0) and $\vec{q_{3}}$ = (- $\frac{1}{2}$, $\frac{1}{2}$, 0) as indicated by arrows in the right panels of Figs. \ref{Neutron1} (b-c) and \ref{Neutron2} (a-c).  The absence of AFM reflections $\frac{1}{2}$00, $0\frac{1}{2}0$, and $\frac{1}{2}\frac{1}{2}0$ provides strong evidence that the magnetic moments are aligned parallel to their propagation vectors ($\frac{1}{2}$, 0, 0), (0, $\frac{1}{2}$, 0) or (- $\frac{1}{2}$, $\frac{1}{2}$, 0) since neutron scattering is only sensitive to the magnetic moment that is perpendicular to the scattering vector. These moment directions correspond to [210], [120] and [-110] directions in the real-space unit cell. Note that these three propagation vectors can be described by a single $\vec{q}$ = ($\frac{1}{2}$, 0, 0) with three equally weighted magnetic domains or by an intrinsic triple-$\vec{Q}$ magnetic order. 
 
\begin{figure*} 
\centering \includegraphics[width=1\linewidth]{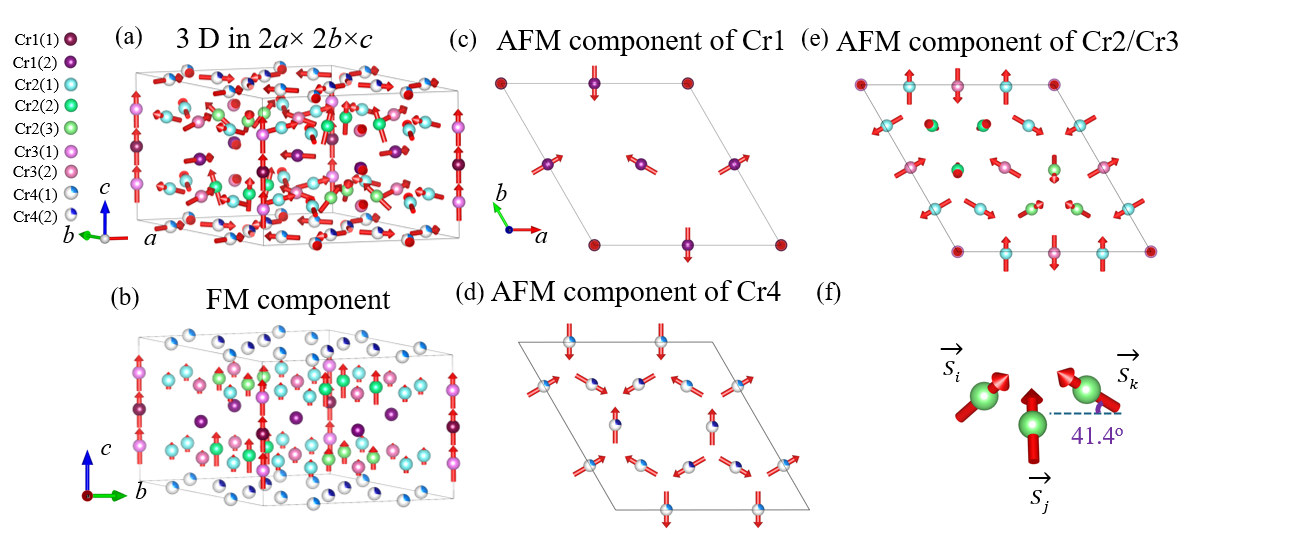}
\caption{
 Triple-$\vec{Q}$ magnetic structure of Cr$_{4.92}$Te$_{8}$ in $T<T_{\rm{t}}$: (a) Three-dimensional representation of the magnetic unit cell with 2$a\times 2b \times c$; (b) the ferromagnetic component along the $c$ axis; and (c-e) the AFM components in the $ab$ plane for different Cr layers; (f). A typical spin triad of the noncoplanar spins in the Cr2/Cr3 layer with canting angle of $\sim$~41.4$^{\circ}$.
}
\label{MagneticStructure2} 
 \end{figure*}

 Tremendous effort has been devoted to carrying out the magnetic symmetry analysis and fitting the TOPAZ data using two categories of magnetic models: 1). an AFM component with $\vec{q}$ = ($\frac{1}{2}$, 0, 0) and three equally weighted magnetic domains, together with a ferromagnetic component with ($\vec{q_{0}}$ = 0); 2). triple-$\vec{Q}$ model with $\vec{q_{1}}$ = ($\frac{1}{2}$, 0, 0), $\vec{q_{2}}$ = (0, $\frac{1}{2}$, 0) and $\vec{q_{3}}$ = (- $\frac{1}{2}$, $\frac{1}{2}$, 0). For the single-$\vec{q}$ ($\frac{1}{2}$,0,0) case, the magnetic unit cell of a single magnetic domain is $2a \times b \times c$, which necessarily breaks the trigonal symmetry, reducing it to a lower symmetry. The symmetry-allowed maximal magnetic space groups for a single $\vec{q}$ = ($\frac{1}{2}$, 0, 0) are summarized in Table S1 in the Supplemental Material. All four magnetic space groups $P_{A}2_{1}/c$ (No.14.83), $P_{A}2/c$ (No.13.73) and $P_{C}2_{1}/m$ (No.11.57), and $P_{C}2/m$ (No.10.49), belong to the monoclinic symmetry, which is of much lower symmetry than the parent lattice space group $P\bar{3}m'1$ (No. 164). In all of these MSGs, half of the Cr1 or Cr4 lattice sites carry no ordered moment, which is not physically meaningful for this system. Therefore, magnetic subgroups with still lower symmetry must also be considered. However, the single $\vec{q}$ = ($\frac{1}{2}$, 0, 0) in these maximal magnetic space groups and subgroups still strictly forbids a finite FM component. We therefore need to combine the ferromagnetic component ($\vec{q_{0}}$ = 0) with AFM $\vec{q}$ = ($\frac{1}{2}$, 0, 0) vector, which further reduce the magnetic symmetries to subgroups, such as $P2'/m'$, $Pm$, etc. 
 Using the advanced capability of JANA to generate three magnetic domains from a single $\vec{q_{1}}$ = ($\frac{1}{2}$, 0, 0), we have tried all the symmetry-allowed maximal magnetic space groups and subgroups. None of them yields a satisfactory fit to the neutron data at 5 K with reasonable moment sizes. In contrast, the high-symmetry trigonal magnetic space group $P\bar{3}m'1$ (No. 164.89), involving the intrinsic triple-$\vec{Q}$ vectors, fits to the neutron data at 5 K well, with a reasonable ordered magnetic moment of 3.91(5)$\mu_B$/Cr. This high ordered moment may imply the existence of high spin Cr$^{2+}$ state ($t_{2g}^3e_g^1$) in Cr$_{4.92}$Te$_{8}$, as has been found in NaCr$_{2}$O$_{4}$\cite{Nocerino2023}. Comparison of the observed and calculated structure factors of the nuclear and magnetic reflections at 5 K are shown in the Fig. S1(c) in the Supporting Information. Note that this triple-$Q$ magnetic space group allows a finite FM component without the need to add the vector $\vec{q_{0}}$ = 0. This magnetic order involves a FM component along the $c$ axis and in-plane AFM components. The refined structural and magnetic parameters are summarized in Table II.

 In general, it is difficult to distinguish between a single-$\vec{q}$ AFM order with three equivalent magnetic domains and a triple-$\vec{Q}$ AFM order. However, we propose that Cr$_{4.92}$Te$_{8}$ hosts a triple-$\vec{Q}$ magnetic configuration for the following reasons: (1) As discussed by Park et al.\cite{Pyeongjae2023}, $\vec{q} = (\frac{1}{2}, 0, 0)$ on a triangular lattice is a special case, because a triple-$Q$ state can be distinguished from a single-$Q$ state by the observation of time-reversal-symmetry-breaking quantities such as a finite FM moment or an anomalous/topological Hall effect. Cr$_{4.92}$Te$_{8}$ indeed exhibits a strong FM component. As discussed in the "Discussion" section below, this triple-$Q$ magnetic order with FM components also provides a magnetic framework that is consistent with the existence of anomalous/topological Hall responses. (2) The ground state is not a purely AFM order, but instead contains a net $\vec{q}=0$ FM component, which imposes additional constraints on the symmetry-allowed magnetic structures. Combined symmetry analysis and JANA refinements of three-domain single-$q$ models allow us to exclude all symmetry-allowed single-$q$ descriptions. (3) The triple-$Q$ order can be constructed from the corresponding single-$Q$ AFM components across three equivalent magnetic domains, together with a $\vec{q}=0$ FM component, which could in principle produce the same neutron diffraction pattern. However, this more complicated magnetic order does not belong to any symmetry-allowed magnetic models using $\vec{q}_{1} = (\frac{1}{2}, 0, 0)$ and and $\vec{q}=0$, and has the lowest triclinic magnetic symmetry, $P1$. From a symmetry perspective, because the high-symmetry trigonal magnetic space group  $P\bar{3}m'1$ yields an excellent fit, invoking the lowest triclinic symmetry, $P1$, is not justified. In particular, the moment directions of the AFM components must point along the high-symmetry directions [210], [120], and [-110] in the real-space unit cell, which, together with the fits to the TOPAZ data, helps rule out several low-symmetry single-$Q$ magnetic models. In contrast, although M$_x$ and M$_y$ for Cr2(1) are free parameters in the triple-$Q$  $P\bar{3}m'1$ model, the refined values satisfy M$_x \approx -M_y$ with good refinement stability, thereby satisfying the requirement for the moment directions. (4) This magnetic structure can be readily understood in terms of relatively simple magnetic exchange couplings and the geometrical configuration, as discussed below. 
 
 It is worth noting that the triple-$\vec{Q}$ vectors in Cr$_{4.92}$Te$_{8}$ are identical to those reported in CoTa$_3$S$_6$\cite{Takagi2023,Pyeongjae2023}, CoNb$_3$S$_6$\cite{Takagi2023}, and Na$_2$Co$_2$TeO$_6$. Interestingly, Na$_2$Co$_2$TeO$_6$ was previously thought to host a single-$\vec{q}_{1} = (\frac{1}{2}, 0, 0)$ AFM order with an orthorhombic magnetic space group $P_C2_12_12_1$ (No.~19.29)\cite{Bera2017}, which is much lower in symmetry than the hexagonal parent phase. Recent studies have instead revealed that it actually exhibits a high-symmetry triple-$\vec{Q}$ coplanar magnetic order with the maximal magnetic space group $P6_{3}2'2'$, derived from the crystal symmetry of $P6_{3}22$\cite{Bera2023,Jin2025}. Similarly, while the crystal symmetry of Cr$_{4.92}$Te$_{8}$ is \(P\bar{3}m1\), its ground-state magnetic structure adopts the maximum magnetic space group $P\bar{3}m'1$.

\begin{table*}
\centering
\caption{Atomic positions, magnetic moments, site symmetry constraints for the magnetic structure at 5 K in Cr$_{4.92}$Te$_{8}$. The magnetic space group is  $P\bar{3}m'1$ (\textit{No}. 164.89) with magnetic unit cell $2a \times 2b \times c$ ($a=b=$7.8791(5)\AA{} and $c=$ 11.8796(7)\AA{}.)}
\label{tab:cr_pos_mag}
\small
\setlength{\tabcolsep}{5pt}
\begin{tabular*}{\textwidth}{@{\extracolsep{\fill}}llllllllll@{}}
\hline
Atom & Occ. & $x$ & $y$ & $z$ & $M_x$ & $M_y$ & $M_z$ & Site symmetry & $|M|$ \\
\hline
Cr1(1) & 1  & 0  & 0  & 0.5 & 0.00 & 0.00 & 3.91(4) & $m_x = m_y = 0$ & 3.91(4) \\
Cr1(2) & 1  & 0  & 0.5 & 0.5 & 4.52(5) & 2.26(2) & 0.00  & $m_y = 0.5\,m_x$ & 3.91(6) \\
Cr2(1) & 1  & 0.2448 & 0.2552 & 0.2547 & 2.15(3) & -2.17(5)& 1.16(12) & --     & 3.92(6) \\
Cr2(2) & 1  & 0.2448 & 0.7552 & 0.2547 & -0.68(6)& 0.68(6) & 3.73(5) & $m_y = -m_x$  & 3.91(10) \\
Cr2(3) & 1  & 0.7448 & 0.2552 & 0.2547 & -1.70(5)& 1.70(5) & 2.57(11) & $m_y = -m_x$  & 3.91(13) \\
Cr3(1) & 1  & 0  & 0  & 0.246 & 0.00 & 0.00 & 3.91(4) & $m_x = m_y = 0$ & 3.91(4) \\
Cr3(2) & 1  & 0.0 & 0.5 & 0.246 & 4.33(8) & 2.17(4) & 1.11(18) & $m_y = 0.5\,m_x$ & 3.9(2) \\
Cr4(1) & 0.2769 & 0  & 0.25 & 0  & 4.52(5) & 2.26(2) & 0.00  & $m_y = 0.5\,m_x$ & 3.91(6) \\
Cr4(2) & 0.2769 & 0.5 & 0.25 & 0.0 & -4.52(5)& -2.26(2)& 0.00  & $m_y = 0.5\,m_x$ & 3.91(6) \\
\hline
\end{tabular*}
\end{table*}

We now examine the details of the triple-$\vec{Q}$ magnetic order in Cr$_{4.92}$Te$_8$. Figure \ref{MagneticStructure2}(a) shows the magnetic order within one magnetic unit cell 2$a\times 2b \times c$. The ferromagnetic components are located at the Cr1, Cr2 and Cr3 sites and are oriented along the $c$-axis, as illustrated in Fig. \ref{MagneticStructure2}(b). Although the ordered moments of Cr1, Cr2, and Cr3 are similar in magnitude, their FM components along the $c$ axis differ, giving rise to the increase in the intensity of the magnetic peak 100 below $T_{\rm{C}}$ (see Fig. \ref{MagneticStructure1}(c)). Figures \ref{MagneticStructure2}(c-e) display the AFM components of the moments in the $ab$ plane on the Cr1, Cr2/Cr3 and Cr4 layers, respectively. They exhibit the following features: 1) While the moments of Cr1(1) ions are symmetry-constrained to the $c$ axis, the moments of Cr1(2) ions lie in the $ab$ plane, forming a 120$^{\circ}$ arrangement. 2). The Cr4 ions exhibit 120$^{\circ}$ triangular AFM order in the \textit{ab} plane without FM component, resembling the AFM components of triple-$Q$ magnetic orders in CoTa$_3$S$_6$\cite{Pyeongjae2023} and Na$_2$Co$_2$TeO$_6$\cite{}. 3) While the moments of Cr3(1) remain aligned along the $c$ axis,  those of Cr3(2) and Cr2 are canted in the quasi-layer, exhibiting both an FM component along the \textit{c} axis and AFM components in the \textit{ab} plane. Note that the moment directions of the AFM components for all the Cr ions are aligned with three high-symmetric $\vec{q}$-vector directions.

\begin{figure*} 
\centering \includegraphics[width=0.8\linewidth]{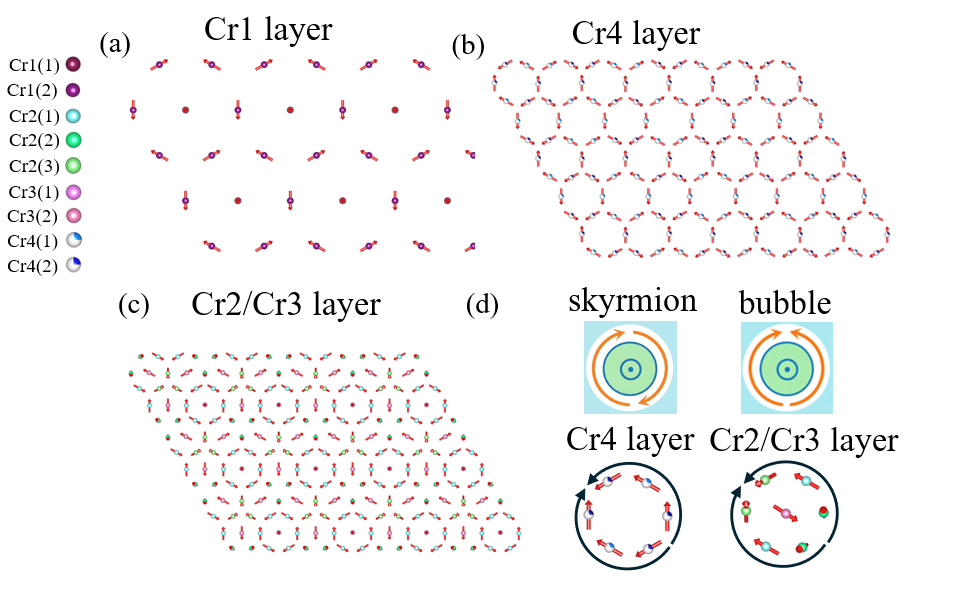}
\caption{
Projections of the magnetic structure in the extended magnetic cells at 5 K: (a) Cr1 layer, (b) Cr4 layer, and (c) Cr2/Cr3 layer. (d) Top: schematic spin textures of a skyrmion and a magnetic bubble. Bottom: head-to-head and tail-to-tail spin arrangements in the Cr4 and Cr2/Cr3 layers of Cr$_{4.92}$Te$_8$, qualitatively resembling bubble-like textures.
}
\label{MagneticStructure3} 
\end{figure*} 
 
 The scalar spin chirality is given by \(\vec{S}{i} \cdot (\vec{S}{j} \times \vec{S}_{k})\)\cite{Martin2008,Kato2010,Solenov2012,Yang2026}. Thus, for the coplanar spins in the Cr4 layer and the spin arrangements in the Cr1 layer, the scalar spin chirality is zero. Strikingly, the magnetic order in the Cr2/Cr3 layer shown in Fig.~\ref{MagneticStructure2} (e) exhibits a noncoplanar magnetic order with a ferromagnetic component. A representative  spin triad consisting of three Cr2(3) spins are illustrated in Fig.~\ref{MagneticStructure2} (f). The local scalar spin chirality for this spin triad is therefore nonzero. Nevertheless, the unprimed spatial inversion symmetry present in the magnetic space group $P\bar{3}m'1$ (No. 164.89) constrains local scalar spin chirality to appear in pairs of opposite signs. Consequently, the macroscopic total scalar spin chirality integrated over the magnetic unit cell strictly vanishes. 
 
 To better visualize the low-temperature magnetic structure, Figure \ref{MagneticStructure3}(a-c) shows the in-plane projections of the spin arrangement in the extended magnetic cells for the Cr1, Cr4, and Cr2/Cr3 layers. The in-plane projections of the magnetic structures in Cr$_{4.92}$Te$_{8}$ exhibit quasi-circular, rotational-like features. However, these features are different from Néel-type skyrmions with clockwise or counterclockwise
 spin rotations/vortex (see Fig. \ref{MagneticStructure3}(d)). Instead, the magnetic structure features a periodic array of hexagonal units and shows local head-to-head or tail-to-tail characteristics, similar to the AFM components of triple-$Q$ magnetic orders in CoTa$_3$S$_6$\cite{Pyeongjae2023} and Na$_2$Co$_2$TeO$_6$\cite{}. Specifically, the spins in the top/bottom Cr4 and middle Cr2/Cr3 layers form two semi-circular segments that meet in an atomic-scale head-to-head (or tail-to-tail) configuration (see Fig. \ref{MagneticStructure3}(d)), qualitatively resembling magnetic-bubble-like textures observed in Cr$_{1+x}$Te$_{2}$ (x=0.45)\cite{Liu2025} or Fe$_{5-\delta}$GeTe$_{2}$\cite{Zhang2022}. 

  At present, we do not claim evidence for skyrmions or magnetic bubbles in Cr$_{4.92}$Te$_8$. Rather, the magnetic structure determined here suggests that the low-temperature triple-$Q$ state may provide a favorable magnetic framework for skyrmion-related or bubble-like phenomena under appropriate conditions. This possibility is relevant because several Cr$_{1+x}$Te$_2$ compounds have previously been reported to host N\'eel-type skyrmions or magnetic bubbles over comparable composition ranges.\cite{Liu2025,Conner2026} Our results therefore motivate further real-space magnetic imaging and field-dependent studies, such as Lorentz transmission electron microscopy, to determine whether such textures can be stabilized in Cr$_{4.92}$Te$_8$ below $T_{\rm{t}}$.

\section{DISCUSSION}

\subsection{Role of self-intercalated Cr4 ions in driving AFM transition at $T_{\rm{t}}$}
The magnetic structure presented above is new and unique in Cr-Te binary compounds. Structurally, Cr$_{4.92}$Te$_{8}$ consists of fully occupied Cr2/Cr3 layers and two intercalated Cr1 and Cr4 layers, as illustrated in Fig. \ref{CrystalStructure}(a-b). At $T_{\rm{t}}<T<T_{C}$, the fully occupied Cr2 and Cr3 layers exhibit ferromagnetic order with negligible moments on the Cr1 and Cr4 ions. This behavior is very similar to that in isostructural Cr$_{4.67}$Te$_{8}$, which has a low Cr4 occupancy of $\sim$12\%, as reported in our previous work\cite{Cao2019}. Note that this type of the FM order persists down to $\approx$ 0 K and represents the ground-state magnetic configuration in Cr$_{4.67}$Te$_{8}$. In sharp contrast, the increased Cr4 concentration in Cr$_{4.92}$Te$_{8}$ leads to a new magnetic transition at $T_{\rm{t}}\approx75$ K, resulting in a more complex magnetic ground state.  While the FM arrangement at the Cr2/Cr3 sites remains intact, a new in-plane antiferromagnetic order emerges at the intercalated Cr4 site, associated with the magnetic structural transformation at the other three Cr sites. Clearly, compared with Cr$_{4.67}$Te$_{8}$, a modest increase of self-intercalated Cr4 ions, by approximately 15\% in Cr$_{4.92}$Te$_{8}$, is sufficient to establish the AFM interaction within the Cr4 layer, which plays a key role in driving the magnetic transition at $T_{\rm{t}}$. Accordingly, the in-plane electrical and magnetic properties are modified as observed in $\chi_{ab}$ and $\rho_{ab}$ (see Fig. \ref{MandTransport}(c) and (e). These results identify intercalant occupancy as a chemically tunable control parameter for reconstructing the magnetic ground state in Cr$_{4.92}$Te$_{8}$.

 \subsection{Geometrical configuration and magnetic interactions}  
Let us now explore the origin of the successive magnetic transitions in Cr$_{4.92}$Te$_{8}$ from the perspective of chemical environment and magnetic interactions. In the Cr--Te, direct exchange interactions are expected when the Cr--Cr distance is below about 2.98 \AA{} \cite{Andresen1970,Bertaut1964}. Within the fully-occupied and intercalated Cr layers in Cr$_{4.92}$Te$_{8}$, the Cr–Cr distances are beyond 3.75 \AA{}, which are too large to facilitate direct exchange interactions. The superexchange (SE) interactions via Cr–Te–Cr should be strong due to the edge- and face-shared CrTe$_{6}$ octahedra. Whether Cr--Cr exhibits ferromagnetic or antiferromagnetic SE interactions depends on geometric configuration such as the Cr–Cr distance, the pathway of Cr--Cr connection, and the Cr–Te–Cr angle. 
 
 \begin{figure*}
\centering \includegraphics[width=1\linewidth]{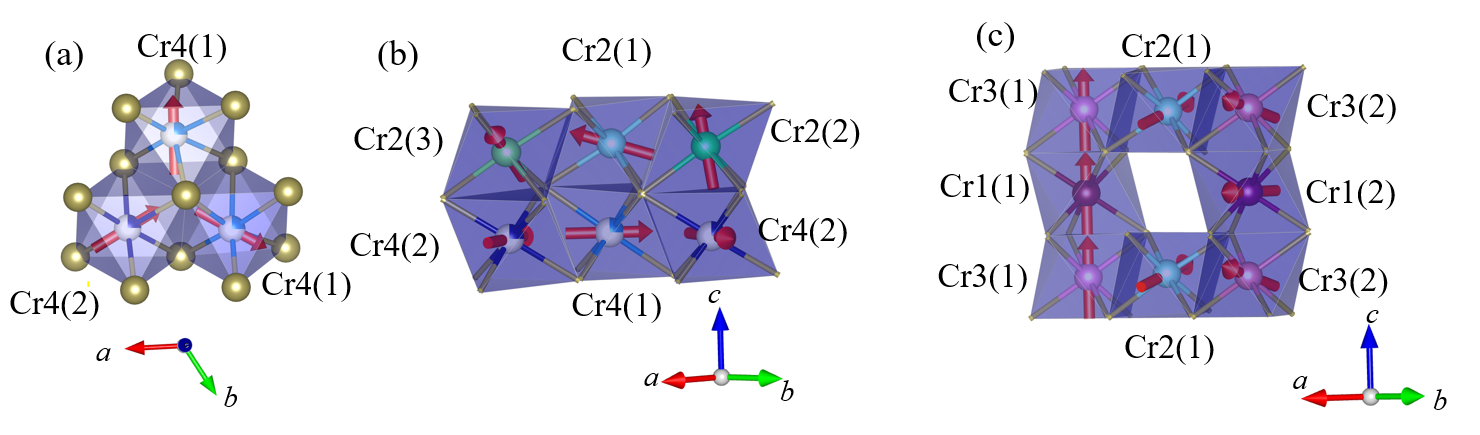}
\caption{
Geometrical configuration and CrTe$_{6}$ octahedron in (a) the Cr4 intralayer, (b) nearby Cr2 and Cr4 interlayers, (c) nearby Cr3 and Cr1 interlayers. 
}
\label{geometric} 
 \end{figure*}
In Cr$_{4.92}$Te$_{8}$, the strong ferromagnetic interactions in the fully occupied Cr layers, composed of Cr2 and Cr3 ions, are expected since the Cr--Te--Cr formed by the nearest Cr2 and/or Cr3 atoms are close to 90$^{\circ}$ according to the Goodenough-Kanamori rule \cite{Goodenough1963}, which is similar to the reported trigonal Cr$_{2}$Te$_{3}$ with a single cell \cite{Andresen1970}. This could explain the ferromagnetic transition at $T_{\rm{C}}$. The increase of the Cr4 occupancy to $\approx$ 27\% in the Cr4 layer appears sufficient to induce intralayer AFM interactions (see Fig. \ref{geometric}(a)). Upon cooling to $T_{\rm{t}}$, such an AFM interaction among Cr4 ions comes into play, leading to the formation of the 120$^{\circ}$ AFM order, which indicates a strong spin frustration within the Cr4 layer. 
 
Given that the Cr4-Te-Cr2 bond angle of approximately 48$^{\circ}$, significantly deviating from 90$^{\circ}$ (see Fig. \ref{geometric}(b)), the Cr2-Cr4 interlayer coupling in Cr$_{4.92}$Te$_{8}$ along the \textit{c} axis via face-shared octahedra is expected to be AFM. While the intralayer FM interaction between Cr2 ions promotes parallel alignment of Cr2 moment along the \textit{c} axis, the interlayer AFM interaction between Cr2 and Cr4 tends to orient the Cr2 moment toward the \textit{ab} plane. This competition between the intralayer FM interaction and the interlayer AFM interaction gives rise to the canted Cr2 moment, while their in-plane AFM components are oriented at 120$^{\circ}$ to each other.   

In addition, below $T_{\rm{t}}$, another interlayer ferromagnetic coupling between Cr3 and Cr1 becomes relevant because the corresponding bond angle through face-shared octahedra is close to 70 $^{\circ}$. The interlayer FM interaction between Cr3(1) and Cr1(1) further stabilizes the Cr3(1) moments along the $c$ axis. However, since the moment direction of Cr1(2) is confined to the $ab$ plane, its interlayer FM interaction with Cr3(2) tends to drive the moment of Cr3(2) to the $ab$ plane, resulting in canted Cr3(2) moments. Together, these interactions define an exchange hierarchy that naturally favors the observed low-temperature triple-$Q$ state. Inelastic neutron scattering experiments on the single-crystal Cr$_{4.92}$Te$_{8}$ are required to resolve accurate magnetic exchange couplings.

\subsection{Implications of the Magnetic Symmetry for Topological Hall Effect}

The magnetic structures determined here for Cr$_{4.92}$Te$_8$ suggest implications for anomalous and topological Hall responses. In the intermediate-temperature phase, $T_{\rm{t}}<T<T_{\rm{C}}$, Cr$_{4.92}$Te$_8$ exhibits a ferromagnetic state with moments primarily aligned along the $c$ axis. Such ferromagnetic order breaks time-reversal symmetry and naturally supports the appearance of an anomalous Hall effect for H//$c$, yielding  $AHE\propto M$. Upon cooling below $T_{\rm{t}}$, the system evolves into a triple-$Q$ noncoplanar magnetic state containing both ferromagnetic and antiferromagnetic components. As is well known, the emergence of the THE is rooted in the scalar spin chirality of noncoplanar magnetic textures\cite{Kimbell2022,Yang2026}. This low-temperature phase generates local scalar spin chirality in the Cr$_2$/Cr$_3$ layers, indicating that a topological Hall effect (THE) may become possible once an applied magnetic field perturbs the symmetry of the noncoplanar texture in a way that lifts the cancellation of opposite local chirality contributions.

\begin{figure}
\centering
\includegraphics[width=0.7\linewidth]{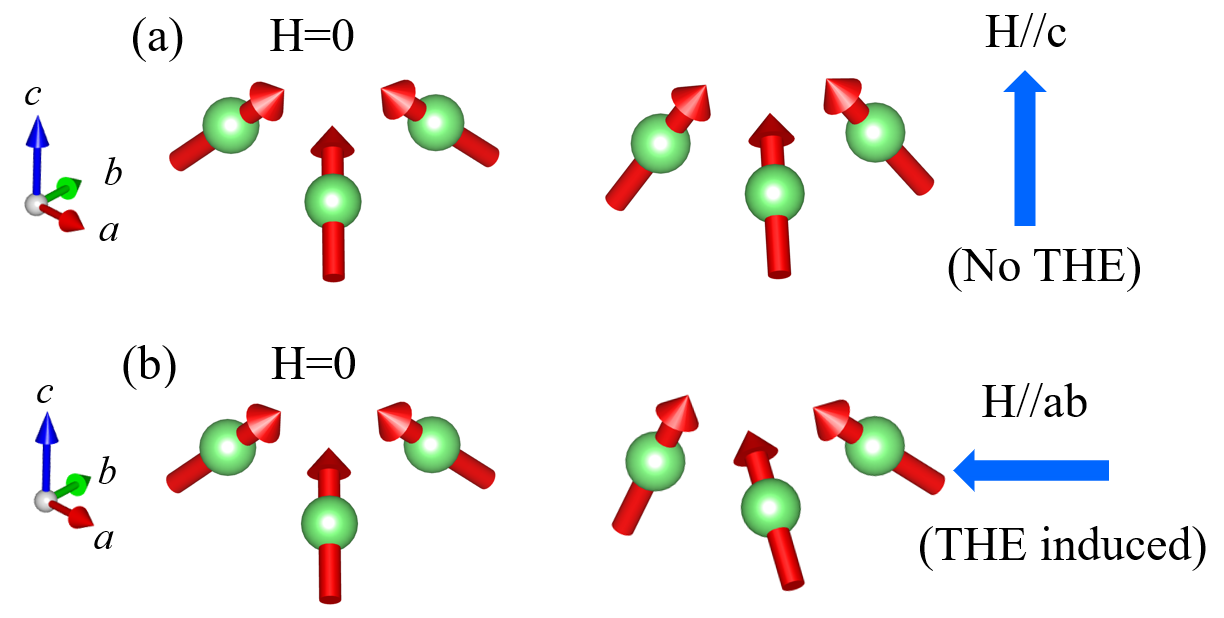}
\caption{
Schematic demonstration of the magnetic field effect on the spin arrangements  in one spin triad with (a) H//$c$ and (b) H//$ab$.
}
\label{SpinChirality}
\end{figure}

When a magnetic field is applied along the out-of-plane $c$ axis to measure $\rho_{xy}$, the external field primarily acts to uniformly polarize the out-of-plane spin components, altering the opening angles of the noncoplanar umbrella-like textures without disturbing the underlying high-symmetry framework (see Fig.~\ref{SpinChirality}(a)). Thus, the primary three-fold rotational symmetry ($3_z$) and the spatial inversion center of the $P\bar{3}m'1$ lattice are largely preserved. Consequently, the symmetry-enforced pairing between local regions of opposite spin triple products remains intact, and the macroscopic total scalar spin chirality is therefore expected to remain zero under moderate field strengths. Thus, no topological Hall effect is expected in this configuration, whereas a sizable AHE is favored by the FM component of the triple-$Q$ state.

In sharp contrast, applying a magnetic field along an in-plane axis explicitly breaks the three-fold rotational symmetry of the trigonal system, leading to a substantial reduction in the effective magnetic symmetry. This in-plane symmetry-breaking field induces asymmetric spin canting and distorts the complex noncoplanar configurations, effectively disrupting the delicate balance required for the zero-sum cancellation of local contributions (see Fig.~\ref{SpinChirality}(b)). As a result, the strict constraint is lifted, giving rise to a finite and controllable macroscopic total spin chirality, which provides a favorable condition for the emergence of a macroscopic topological Hall effect in $\rho_{zx}$. Direct Hall measurements on Cr$_{4.92}$Te$_8$, especially in these two field configurations, will be important for testing this scenario explicitly.

Our scenario is particularly relevant to isostructural trigonal Cr$_5$Te$_8$\cite{Liu2018,Liu2019,Wang2019}, whose composition and lattice constants are very close to those of Cr$_{4.92}$Te$_8$, and which shares very similar magnetic properties. Cr$_5$Te$_8$ exhibits magnetic behavior closely resembling that observed here, including a ferromagnetic transition below a similar temperature of 220 K and a lower-temperature evolution toward a more complex magnetic state with antiferromagnetic character\cite{Liu2018,Liu2019,Wang2019}. Given these strong similarities, we expect the magnetic framework established here for Cr$_{4.92}$Te$_8$ to be applicable, at least qualitatively, to trigonal Cr$_5$Te$_8$. Transport measurements show that a robust AHE $\rho_{xy}$\cite{Liu2018} was indeed found to appear below $T_{\rm C}$\cite{Liu2018,Wang2019} in trigonal Cr$_5$Te$_8$. In this configuration, the magnetic field is applied along the $c$ axis with in-plane current ($I$) and the experimental $\rho_{xy}$ signal is proportional to the magnetization. No THE was observed in this geometry down to 0 K. In contrast, at low temperatures, a THE was observed in $\rho_{zx}$ when the magnetic field is applied within the $ab$ plane with $I$//$c$.\cite{Wang2019} In this sense, the reported AHE and THE in Cr$_5$Te$_8$ support the scenario proposed here. More broadly, these results suggest that field-direction-dependent perturbations of a noncoplanar triple-$Q$ magnetic state may play an important role in shaping Hall responses throughout the self-intercalated Cr$_{1+x}$Te$_2$ family.

\section{Summary and conclusion}

In conclusion, we discovered a self-intercalation induced rare triple-$Q$ noncoplanar magnetic order as the ground state of the van der Waals material Cr$_{4.92}$Te$_{8}$.  The system evolves from an intermediate-temperature ferromagnetic phase into a low-temperature rare triple-$Q$ noncoplanar state with local scalar spin chirality and atomic-scale head-to-head or tail-to-tail antiferromagnetic components. This work further identifies the partially occupied Cr$_4$ sublattice as a key chemical degree of freedom in stabilizing the low-temperature triple-$Q$ state, thereby linking vacancy/intercalation chemistry directly to chirality-bearing noncoplanar magnetism. Furthermore, the magnetic framework established here suggests a natural connection between the ferromagnetic phase and anomalous Hall behavior, and between the low-temperature triple-$Q$ phase and field-configuration-dependent topological Hall responses.

Further investigations of the anomalous Hall effect, topological Hall effect, and real-space magnetic imaging on Cr$_{4.92}$Te$_{8}$ are warranted. Applying external magnetic fields or uniaxial pressure offers a promising route to tailor the multiple-$Q$ order for engineering macroscopic magnetic and topological properties. More broadly, our results demonstrate how intercalation chemistry can reorganize exchange pathways to access magnetic states beyond the single-$Q$ framework commonly assumed for self-intercalated chromium tellurides. We anticipate that this chemical strategy will prove valuable for designing noncoplanar magnetism, tunable Hall responses, and related topological phenomena in van der Waals materials.


\section{Acknowledgments} 
This research used resources at the High Flux Isotope Reactor and Spallation Neutron Source, a DOE Office of Science User Facility operated by the Oak Ridge National Laboratory. The beam time was allocated to TOPAZ on proposal number IPTS-21183.1 and WAND$^2$ on proposal number IPTS-18064.1. This work was partially (R.J.) supported by Grant No. DE-SC0024501 funded by the U.S. Department of Energy, Office of Science.

 \section{Supporting Information Available} 

 Supplementary information: Supplementary figures showing the fits to the single crystal data at 220, 100 and 5 K, and a supplementary table summarizing the symmetry-allowed maximal magnetic space groups with $\vec{q}$ = ($\frac{1}{2}$, 0, 0) in Cr$_{4.92}$Te$_{8}$.

 \bibliography{Refs}

\clearpage
\setcounter{section}{0}
\setcounter{figure}{0}
\setcounter{table}{0}
\setcounter{equation}{0}
\renewcommand{\thesection}{S\arabic{section}}
\renewcommand{\thefigure}{S\arabic{figure}}
\renewcommand{\thetable}{S\arabic{table}}
\renewcommand{\theequation}{S\arabic{equation}}
\setcounter{page}{1}
\renewcommand{\thepage}{S\arabic{page}}
\begin{center}
{\Large\bfseries Supplementary Information for\\[0.5em]
Self-Intercalation induced Triple-$Q$ Noncoplanar Magnetic Order with Local Scalar Spin Chirality in van der Waals Cr$_{4.92}$Te$_{8}$\par}
\vspace{1em}
{Qiang Zhang, Guixin Cao, Xiaoping Wang, Tsung-Han Yang, Matthias Frontzek, and Rongying Jin\par}
\end{center}
\vspace{1em}

 \begin{figure}
\centering \includegraphics[width=1\linewidth]{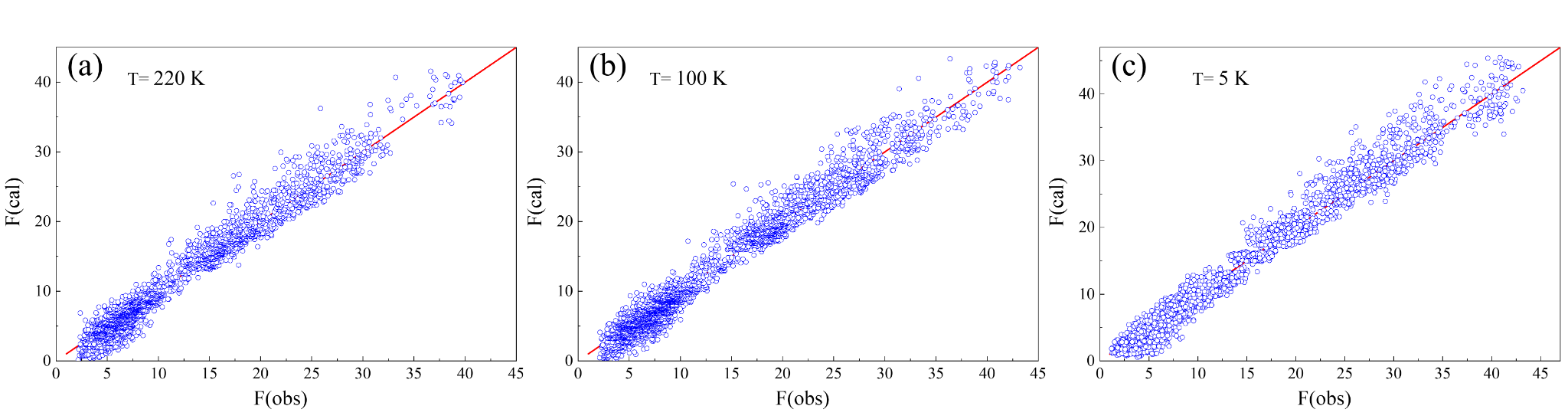}
\caption{ 
 Comparison of the observed and calculated structure factors of (a) the nuclear reflections at 220 K, (b) the nuclear and magnetic reflections at 100 K, (c) the nuclear and magnetic reflections at 5 K.}
\label{SI:Neutron2}
\end{figure}

\begin{table}[htbp]
\centering
\caption{Atomic positions and magnetic moments for the symmetry-allowed maximal magnetic space groups with $\vec{q}$ = ($\frac{1}{2}$, 0, 0). The atomic positions are given in the magnetic unit cell of 2$a\times b \times c$.}
\begin{tabular}{l!{\vrule}l!{\vrule}lll!{\vrule}l}
\hline
Magnetic space group & Atom & $x$ & $y$ & $z$ & Magnetic moment \\
\hline
\multirow{6}{*}{$P_{A}2_{1}/c$~(No.14.83)}
& Cr1    & 0.00000 & 0.00000 & 0.50000 & \((2M_y,\, M_y,\, M_z)\) \\
& Cr2(1) & 0.24432 & 0.51136 & 0.25611 & \((M_x,\, M_y,\, M_z)\) \\
& Cr2(2) & 0.51137 & 0.51137 & 0.25611 & \((2M_y,\, M_y,\, M_z)\) \\
& Cr3    & 0.00000 & 0.00000 & 0.24756 & \((2M_y,\, M_y,\, M_z)\) \\
& Cr4(1) & 0.25000 & 0.00000 & 0.00000 & \((0,\,0,\,0)\) \\
& Cr4(2) & 0.00000 & 0.50000 & 0.00000 & \((2M_y,\, M_y,\, M_z)\) \\
\hline
\multirow{6}{*}{$P_{A}2/c$~(No.13.73)}
& Cr1    & 0.00000 & 0.00000 & 0.50000 & \((0,\,0,\,0)\) \\
& Cr2(1) & 0.24432 & 0.51136 & 0.25611 & \((M_x,\, M_y,\, M_z)\) \\
& Cr2(2) & 0.51137 & 0.51137 & 0.25611 & \((2M_y,\, M_y,\, M_z)\) \\
& Cr3    & 0.00000 & 0.00000 & 0.24756 & \((2M_y,\, M_y,\, M_z)\) \\
& Cr4(1) & 0.25000 & 0.00000 & 0.00000 & \((M_x,\, M_y,\, M_z)\) \\
& Cr4(2) & 0.00000 & 0.50000 & 0.00000 & \((0,\,0,\,0)\) \\
\hline
\multirow{6}{*}{$P_{C}2_{1}/m$~(No.11.57)}
& Cr1    & 0.00000 & 0.00000 & 0.50000 & \((0,\,0,\,0)\) \\
& Cr2(1) & 0.24432 & 0.51136 & 0.25611 & \((M_x,\, M_y,\, M_z)\) \\
& Cr2(2) & 0.51137 & 0.51137 & 0.25611 & \((0,\, M_y,\, 0)\) \\
& Cr3    & 0.00000 & 0.00000 & 0.24756 & \((0,\, M_y,\, 0)\) \\
& Cr4(1) & 0.25000 & 0.00000 & 0.00000 & \((M_x,\, M_y,\, M_z)\) \\
& Cr4(2) & 0.00000 & 0.50000 & 0.00000 & \((0,\,0,\,0)\) \\
\hline
\multirow{6}{*}{$P_{C}2/m$~(No.10.49)}
& Cr1    & 0.00000 & 0.00000 & 0.50000 & \((0,\, M_y,\, 0)\) \\
& Cr2(1) & 0.24432 & 0.51136 & 0.25611 & \((M_x,\, M_y,\, M_z)\) \\
& Cr2(2) & 0.51137 & 0.51137 & 0.25611 & \((0,\, M_y,\, 0)\) \\
& Cr3    & 0.00000 & 0.00000 & 0.24756 & \((0,\, M_y,\, 0)\) \\
& Cr4(1) & 0.25000 & 0.00000 & 0.00000 & \((0,\,0,\,0)\) \\
& Cr4(2) & 0.00000 & 0.50000 & 0.00000 & \((0,\, M_y,\, 0)\) \\
\hline
\end{tabular}
\end{table}


\end{document}